\documentclass[aps,pra,twocolumn,superscriptaddress,floatfix,longbibliography,nofootinbib]{revtex4-2}

\usepackage[utf8]{inputenc}
\usepackage[T1]{fontenc}
\usepackage{amsmath,amssymb,mathtools,bm}
\usepackage{dsfont}
\usepackage{graphicx}
\usepackage{xcolor}
\usepackage[colorlinks=true,linkcolor=blue!60!black,citecolor=blue!60!black,urlcolor=blue!60!black]{hyperref}

\newcommand{\1}{\mathds{1}}
\newcommand{\x}{\mathbf{x}}
\newcommand{\y}{\mathbf{y}}
\newcommand{\z}{\mathbf{z}}
\newcommand{\yc}[1]{\mathbf{y}^{(#1)}}
\newcommand{\f}{\mathbf{f}}
\newcommand{\classfree}{\varnothing}

\newcommand{\zbar}{\bar{\mathbf{z}}}
\newcommand{\Tr}{\operatorname{Tr}}
\definecolor{figblue}{HTML}{1F4E79}
\definecolor{figorange}{HTML}{C8691C}
\definecolor{figgrey}{HTML}{6B6B6B}

\newcommand{\figoneclass}{5}
\newcommand{\figonemax}{0}
\newcommand{\figoned}{8}
\newcommand{\figthreeclass}{T-shirt}
\newcommand{\figthreemax}{shirt}

\usepackage{orcidlink}
\begin{document}

\title{Energy-based quantum machine learning model for classification with qudits}

\author{Marcin P{\l}odzie{\'n}\,\orcidlink{0000-0002-0835-1644}}
\email{marcin.plodzien@uj.edu.pl}
\affiliation{Institute of Theoretical Physics, Faculty of Physics, Astronomy and Applied Computer Science, Jagiellonian University, {\L}ojasiewicza 11, 30-348 Krak{\'o}w, Poland}

\date{\today}

\begin{abstract}
In quantum machine learning the features of classical data are usually encoded in a quantum state vector. Here, each feature and each class is represented instead by a trainable Hermitian operator acting on a single qudit. An image together with a candidate label then defines a Hamiltonian, and the label with the lowest ground-state energy is predicted, as in classical energy-based models. The gradient of the loss function is given analytically by expectation values of observables, hence it can be estimated on a quantum device from the same measurements which provide the class energies. Finally, we consider two qudits which receive different inputs, and we show that they have to interact in order to decide whether both inputs belong to the same class.
\end{abstract}

\maketitle

\section{Introduction}

\begin{figure*}[t]
\centering
\includegraphics[width=\textwidth]{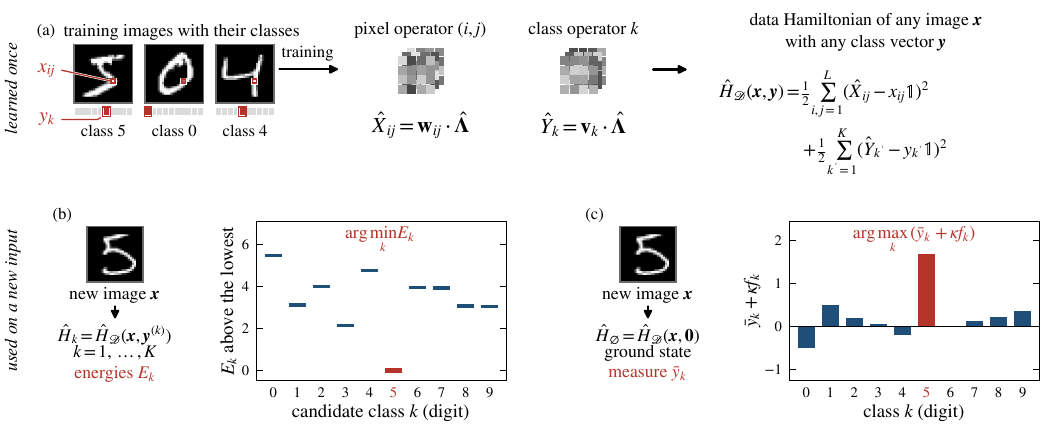}
\caption{Qudit classifier during training (top) and for a new input (bottom). (a) The red squares mark the same pixel position $(i,j)$ in each image (with intensity $x_{ij}$), while the rectangle below each image marks the entry $y_k$ for its class $k$. A vector $\mathbf w_{ij}$ of $d^2$ real coefficients is learned for each pixel position and a vector $\mathbf v_k$ of $d^2$ real coefficients for each class. In the dot products for $\hat X_{ij}$ and $\hat Y_k$ [Eq.~\eqref{eq:parametrisation}], $\hat{\bm\Lambda}=(\1,\hat\Lambda_1,\ldots,\hat\Lambda_{d^2-1})$ contains the identity and the $d^2-1$ generalised Gell-Mann matrices. The operators define the data Hamiltonian $\hat H_{\mathcal D}(\x,\y)$ for any image $\x$ and class vector $\y$, see Eq.~\eqref{eq:hamiltonian}. (b) In the energy readout, $\x$ is paired with each of the $K$ class vectors $\yc{k}$ of Eq.~\eqref{eq:class_vectors}. The resulting Hamiltonians $\hat H_k(\x)$ of Eq.~\eqref{eq:class_hamiltonian} give the ground-state energies $E_k$, and the class is selected by the lowest energy. (c) In the measurement readout, $\y$ is set to its training mean, i.e., to zero. The class operators are measured in the ground state of $\hat H_{\classfree}(\x)$, and the class is predicted from their expectation values $\bar y_k$ and the training frequencies $f_k$, Eq.~\eqref{eq:measurement_readout}. Both readouts give $5$ for the same MNIST test image, with operators trained on the class energies at $d=8$.}
\label{fig:concept}
\end{figure*}

In quantum machine learning protocols the processing of classical data starts with an embedding of the features in a vector of the Hilbert space. In the standard approach one constructs a unitary operator which depends on the classical input and which, acting on a fixed initial state, prepares the state vector representing the features~\cite{Schuld2019,SchuldSwekeMeyer2021}. In the case of a single qudit, the input can be encoded repeatedly~\cite{Wach2023}, or the classes can be represented by the different outcomes of a measurement~\cite{Adhikary2020,Souza2025}.

An alternative approach is to associate each classical feature with a Hermitian operator acting on the Hilbert space~\cite{Abanov2026}. In this case the input specifies a matrix, whose eigenvectors can be used in order to assign class scores, as is done in parametric matrix models~\cite{Cook2025}. In particular, the features together with their operators determine a Hamiltonian~\cite{Abanov2026}, and the input can be classified by measuring a set of observables (one for each class) in the ground state of such a Hamiltonian~\cite{Candelori2026}.

In such a classifier the Hamiltonian depends on the input alone, and so does its ground state, i.e., all the candidate labels are compared in the same state and the energy plays no role in the decision. On the contrary, in classical energy-based models an energy is assigned to every pair of an input and a label, and the label of the lowest energy is selected~\cite{LeCun2006}, as in the classification~\cite{Hinton2002,Larochelle2008} with a Boltzmann machine~\cite{Ackley1985}. The question arises whether the operator embedding allows one to construct such a model, in which the label enters the Hamiltonian and the ground state can adjust to it.

In this work we propose an energy-based model for classification with qudits, in which each pixel position and each class is represented by a trainable Hermitian operator. An image together with a candidate label defines a Hamiltonian acting on the $d$-dimensional Hilbert space of a qudit, and the ground-state energy of this Hamiltonian is the energy which the model assigns to the pair, so that the label with the lowest energy is predicted, see Fig.~\ref{fig:concept}.

In quantum Boltzmann machines used for classification~\cite{Amin2018,Zoufal2021} the label selects a subspace of the output qubits, whereas here every candidate label has its own Hamiltonian, which acts on the full Hilbert space of the qudit. The whole training set can also be encoded in a single Hamiltonian, and the labels are then compared by expectation values in one ground state common to all the inputs~\cite{Molteni2026}. In order to see what is gained when the state adjusts to the label, we compare this prediction with the one obtained from the expectation values of the class operators in a single state common to all the labels, as in Ref.~\cite{Candelori2026}.

We show that the qudit can predict more classes than it has levels only if the pixel operators do not commute with the class operators. Moreover, the operators can be trained from measurements performed on the ground states. In numerical simulations for the MNIST and Fashion-MNIST data sets the prediction by the lowest energy turns out to be more accurate than the prediction in a single state with the same trained operators, whereas the difference becomes small if the operators are trained separately for each of the two predictions. In addition, the minima of the learned energy landscape represent prototypes of the classes, in analogy to the patterns stored in a Hopfield network~\cite{Hopfield1982,Amit1985}. Finally, we consider two qudits which receive different parts of the input and share the label, and we analyse when an interaction between the qudits is needed.

\section{Qudit energy-based classifier}
\label{sec:model}

One trainable operator is assigned to each pixel position and one to each class [see Fig.~\ref{fig:concept}(a)]. Note that the operators are the same for all the images; what varies is the set of pixel intensities (from image to image) and the class vector (from one candidate to the next).

\subsection{Hamiltonian of an image and a candidate label}

In an operator embedding each feature is associated with its own Hermitian matrix~\cite{Abanov2026}. Here, each pixel $(i,j)$ of an image with $L$ rows and $L$ columns is represented by a Hermitian operator $\hat X_{ij}$ on the Hilbert space $\mathcal H$ of a qudit with $d$ levels, which we call a pixel operator; its expectation value in a state of the qudit is the intensity that this state assigns to the pixel. In the same way, each class $k'$ ($k'=1,\dots,K$) is represented by a Hermitian operator $\hat Y_{k'}$, which we call a class operator, and its expectation value is the entry $k'$ of the class vector $\y\in\mathbb R^K$ that the state assigns. The class can be predicted by measuring these operators~\cite{Candelori2026}; here, however, they enter the Hamiltonian as well.

The intensities $x_{ij}$ of an image $\x$ specify the image Hamiltonian $\hat H_{\mathcal X}(\x)$~\cite{Abanov2026,Steinacker2021}. The same displacement construction is applied to the class vector $\y$, and the resulting class Hamiltonian is added to the image Hamiltonian. Thus, for the image together with the candidate label we obtain the data Hamiltonian
\begin{subequations}\label{eq:hamiltonian}
\begin{align}
\hat H_{\mathcal D}(\x,\y)&=\hat H_{\mathcal X}(\x)+\hat H_{\mathcal C}(\y),\label{eq:joint_h}\\
\hat H_{\mathcal X}(\x)&=\frac12\sum_{i,j=1}^L(\hat X_{ij}-x_{ij}\1)^2,\label{eq:image_h}\\
\hat H_{\mathcal C}(\y)&=\frac12\sum_{k'=1}^K(\hat Y_{k'}-y_{k'}\1)^2 .\label{eq:class_h}
\end{align}
\end{subequations}
where $\1$ denotes the identity on the qudit. Each intensity $x_{ij}$, as well as each entry $y_{k'}$ of the class vector, shifts its operator by a multiple of the identity. The lowest eigenvalue gives the energy of the pair,
\begin{equation}
E(\x,\y) = \min_{\lVert\psi\rVert=1}\,\langle\psi|\hat H_{\mathcal D}(\x,\y)|\psi\rangle ,
\label{eq:energy}
\end{equation}
where the minimum is taken over the normalised states $|\psi\rangle$ of the qudit.

The meaning of this energy can be seen from the image Hamiltonian, since in a normalised state $|\psi\rangle$ the expectation values $\bar x_{ij}(\psi)=\langle\psi|\hat X_{ij}|\psi\rangle$ form an image $\bar{\mathbf x}(\psi)$, whose squared distance from the input contributes to the energy~\cite{Abanov2026},
\begin{equation}
\langle\psi|\hat H_{\mathcal X}(\x)|\psi\rangle
= \tfrac12\lvert\bar{\mathbf x}(\psi)-\x\rvert^2+\tfrac12\sigma_X^2(\psi),
\label{eq:energy_identity}
\end{equation}
where $\sigma_X^2(\psi)=\sum_{i,j}(\langle\psi|\hat X_{ij}^2|\psi\rangle-\bar x_{ij}^2)$ is the sum of the pixel variances. Indeed, by expanding the square for a single pixel, and by adding and subtracting $\bar x_{ij}^2$, one obtains $\langle\psi|(\hat X_{ij}-x_{ij}\1)^2|\psi\rangle=(\bar x_{ij}-x_{ij})^2+\langle\psi|\hat X_{ij}^2|\psi\rangle-\bar x_{ij}^2$. The class Hamiltonian is decomposed in the same way, and the ground state minimises the sum of all these terms.

\subsection{Data, class vectors and parametrisation}
\label{sec:operators}

We consider grey-scale images of $L^2$ pixels in $L$ rows and $L$ columns, and a training set of $N_{\rm tr}$ such images with known classes $k_n\in\{1,\dots,K\}$, $n=1,\dots,N_{\rm tr}$. The mean training image is subtracted from each training or test image. The resulting intensity $x_{ij}$ of the pixel in row $i$ and column $j$ ($i,j=1,\dots,L$) is an entry of the image vector $\x\in\mathbb R^{L^2}$, while $\x^{(n)}$ denotes the vector of training image $n$. The training data set is the pair $\mathcal D=(\mathcal X,\mathcal C)$, which consists of the images $\mathcal X=\{\x^{(n)}\}_{n=1}^{N_{\rm tr}}$ and their classes $\mathcal C=\{k_n\}_{n=1}^{N_{\rm tr}}$. Finally, the Hilbert space of the qudit is $\mathcal H=\mathbb C^d$ with the orthonormal basis $|\ell\rangle$, $\ell=0,\dots,d-1$.

A candidate label $k$, i.e., one of the $K$ classes whose energy is to be evaluated, is represented by the fixed class vector
\begin{subequations}\label{eq:class_vectors}
\begin{align}
\yc{k}&=\kappa\,(\mathbf e_k-\f),\label{eq:class_vector_form}\\
y^{(k)}_{k'}&=\kappa\,(\delta_{kk'}-f_{k'}),\label{eq:class_component}
\end{align}
\end{subequations}
where $\mathbf e_k$ is the one-hot vector of class $k$ (with entries $\delta_{kk'}$), and $\f$ is the average of the one-hot vectors of the training images; its entry $f_{k'}=N_{\rm tr}^{-1}\sum_{n=1}^{N_{\rm tr}}\delta_{k_n k'}$ is the fraction of training images in class $k'$. Therefore, the class vectors average to zero over the training images, as the images do. The size of the entries of the class vector relative to the pixel intensities is set by the fixed weight $\kappa>0$.

The operators are expanded in a fixed basis of Hermitian matrices, which consists of the identity $\hat\Lambda_0=\1$ and the $d^2-1$ traceless generalised Gell-Mann matrices $\hat\Lambda_\mu$. For $\mu,\nu=1,\dots,d^2-1$ we use the normalisation $\Tr\hat\Lambda_\mu\hat\Lambda_\nu=2\delta_{\mu\nu}$~\cite{Kimura2003,Bertlmann2008}. The expansions read
\begin{subequations}\label{eq:parametrisation}
\begin{align}
\hat X_{ij}&=\sum_{\mu=0}^{d^2-1} w_{ij,\mu}\,\hat\Lambda_\mu,\label{eq:pixel_basis}\\
\hat Y_{k'}&=\sum_{\mu=0}^{d^2-1} v_{k',\mu}\,\hat\Lambda_\mu .\label{eq:class_basis}
\end{align}
\end{subequations}
The real numbers $w_{ij,\mu}$ form the coefficient vector $\mathbf w_{ij}\in\mathbb R^{d^2}$ of pixel $(i,j)$, and the real numbers $v_{k',\mu}$ form the coefficient vector $\mathbf v_{k'}\in\mathbb R^{d^2}$ of class $k'$. Since every operator is Hermitian for any real coefficients, no constraint is needed in the training. In the following $\mathcal W$ denotes the set of the $L^2$ vectors $\mathbf w_{ij}$ (one for every pixel position, shared by all images of the data set) and $\mathcal V$ the set of the $K$ vectors $\mathbf v_{k'}$ (one for every class). Together these sets specify the operators by $(L^2+K)\,d^2$ real coefficients.

\subsection{Class energies and energy readout}

By substituting the candidate class vectors into Eq.~\eqref{eq:hamiltonian} we obtain $K$ Hamiltonians for each image. Namely, for class $k$ the vector in Eq.~\eqref{eq:class_vectors} gives
\begin{equation}
\hat H_k(\x) = \hat H_{\mathcal D}\bigl(\x,\yc{k}\bigr), \qquad k=1,\dots,K ,
\label{eq:class_hamiltonian}
\end{equation}
with ground states $|\psi_k\rangle$ and ground-state energies (the class energies of the image)
\begin{equation}
E_k(\x) = E\bigl(\x,\yc{k}\bigr) = \langle\psi_k|\hat H_k(\x)|\psi_k\rangle .
\label{eq:class_energy}
\end{equation}
The image Hamiltonian and all $K$ class operators are shared by all candidates; only the class vector changes. By applying Eq.~\eqref{eq:energy_identity} to each sum in Eq.~\eqref{eq:hamiltonian} one can see when $E_k$ is small: a single state has to reproduce both the image and the candidate class vector with small errors and small operator variances.

In order to classify a new image $\x$ with the trained operators, its $K$ energies $E_k(\x)$ of Eq.~\eqref{eq:class_energy} are evaluated, each of them in the ground state of one candidate label [see Fig.~\ref{fig:concept}(b)]. In the energy readout the class of the lowest energy is predicted,
\begin{equation}
k_{\mathrm{en}}(\x) = \underset{k\in\{1,\dots,K\}}{\arg\min}\,E_k(\x) .
\label{eq:energy_readout}
\end{equation}

\subsection{Number of classes predicted by a single qudit}

Although all $K$ class operators act on the same qudit, the number of predicted classes can exceed $d$, since the class is inferred from mean values and not from one of the $d$ outcomes of a single measurement. This requires, however, that the pixel operators do not commute with the class operators. Indeed, let us assume that every pixel operator commutes with every class operator, i.e., $[\hat X_{ij},\hat Y_{k'}]=0$ for all $i,j$ and $k'$, whereas the pixel operators need not commute with each other, and neither do the class operators. In Appendix~\ref{app:commuting} we prove that in such a case the energy readout predicts at most $d$ different classes, whatever the images are.

Consequently, for $K>d$ classes with the same number of test images the accuracy cannot exceed $d/K$, and an accuracy above this value requires at least one pixel operator and one class operator which do not commute. The operators trained below exceed this value at every dimension $d<K$ considered here (Table~\ref{tab:own_loss}). The possibility of distinguishing more classes than levels as such is known already for a single qubit with data re-uploading~\cite{PerezSalinas2020}.
\subsection{Training}
\label{sec:training}

In order to make the energy readout return the true class, the operators are trained on the data set $\mathcal D$. In the training the $K$ energies of an image are turned into class probabilities,
\begin{equation}
p(k\,|\,\x) = \frac{e^{-\gamma E_k(\x)}}{\sum_{k'=1}^{K} e^{-\gamma E_{k'}(\x)}} ,
\label{eq:class_probability}
\end{equation}
where $\gamma$ is a positive number which sets how strongly an energy difference between two classes favours one of them; it is independent of the qudit temperature and does not affect Eq.~\eqref{eq:energy_readout}. 

The optimised parameters $\theta$ are the pixel coefficients $w_{ij,\mu}$, the class coefficients $v_{k',\mu}$ and $\ln\gamma$ (which keeps $\gamma$ positive). The loss of the training image $n$ is given by the cross-entropy
\begin{equation}
\mathcal L_n = -\ln p(k_n\,|\,\x^{(n)}) = \gamma E_{k_n}(\x^{(n)})+\ln\sum_{k=1}^{K} e^{-\gamma E_k(\x^{(n)})} ,
\label{eq:image_loss}
\end{equation}
which decreases when the energy of the image with its true class is lowered, as well as when its energies with the other classes are raised. The loss of the training set, called the energy loss in the following, is then given by the average
\begin{equation}
\mathcal L_{\mathrm{en}} = \frac{1}{N_{\rm tr}}\sum_{n=1}^{N_{\rm tr}} \mathcal L_n ,
\label{eq:energy_loss}
\end{equation}
and training minimises it.

The training starts from random coefficients and $\gamma=1$ and proceeds in steps, in each of which a minibatch of $B$ images is drawn. The ground state and the energy of each of the $K$ candidate Hamiltonians are computed for every image in the batch, and the derivatives $\partial\mathcal L_n/\partial\theta$ are averaged over the images. All the parameters are then updated by means of the Adam optimisation algorithm~\cite{Kingma2014}, with the numerical protocol described in Appendix~\ref{app:numerics}.

\subsubsection{Analytical gradients of the loss}

According to the Hellmann--Feynman theorem~\cite{Feynman1939}, for a coefficient $\theta$ and a nondegenerate ground state we have $\partial_\theta E_k = \langle\psi_k|\partial_\theta\hat H_k|\psi_k\rangle$. The derivatives of the loss are therefore fully determined by expectation values in the same ground states which are used to compute the energies. Hence, in contrast to quantum equilibrium propagation~\cite{Scellier2026,Wanjura2025}, no perturbation of the Hamiltonian is needed. By differentiating Eq.~\eqref{eq:image_loss} we arrive at
\begin{equation}
\begin{split}
\frac{\partial\mathcal L_n}{\partial\theta} = \gamma\Bigl[&\langle\psi_{k_n}|\partial_\theta\hat H_{k_n}|\psi_{k_n}\rangle\\
&- \sum_{k=1}^{K} p(k\,|\,\x^{(n)})\,\langle\psi_k|\partial_\theta\hat H_k|\psi_k\rangle\Bigr].
\end{split}
\label{eq:discriminative_gradient}
\end{equation}
In the gradient descent the first term lowers the energy of the true class, whereas the sum raises the energies of the classes in proportion to their probabilities. Since the Hamiltonians are independent of $\gamma$, the remaining gradient component reads
\begin{equation}
 \partial_{\ln\gamma}\mathcal L_n=\gamma\left(E_{k_n}-\sum_{k=1}^K p(k\,|\,\x^{(n)})E_k\right).
 \label{eq:log_scale_gradient}
\end{equation}
Both contributions to the gradient are derived in Appendix~\ref{app:loss}.

In order to write formulas which apply to pixels and classes alike, we use a single index $a$, with $\z=(\x,\y)$ and $N=L^2+K$, i.e., the pixels (in row order) are the first $L^2$ entries of $\z$, which are followed by the $K$ entries of the class vector. Consequently, $\hat Z_a$ stands for $\hat X_{ij}$ when $a=(i-1)L+j$ and for $\hat Y_{k'}$ when $a=L^2+k'$, and by $\theta_{a,\mu}$ we denote the corresponding coefficient ($w_{ij,\mu}$ or $v_{k',\mu}$, respectively).

In the case of the coefficient $\theta_{a,\mu}$ of the operator $\hat Z_a$, the derivative of the Hamiltonian in Eq.~\eqref{eq:discriminative_gradient} involves only the term $\tfrac12(\hat Z_a-z^{(k)}_a\1)^2$ of $\hat H_k$ which contains this operator, and it is equal to $\tfrac12\{\hat Z_a-z^{(k)}_a\1,\hat\Lambda_\mu\}$, where $z^{(k)}_a$ denotes the entry of the joint vector $(\x^{(n)},\yc{k})$ which belongs to $\hat Z_a$. With the Hermitian operator
\begin{equation}
\hat G^{(k)}_a=\frac12\bigl\{\hat Z_a-z^{(k)}_a\1,\,|\psi_k\rangle\langle\psi_k|\bigr\},
\label{eq:matrix_gradient}
\end{equation}
the derivative of the energy reads $\partial E_k/\partial\theta_{a,\mu}=\Tr\bigl[\hat G^{(k)}_a\hat\Lambda_\mu\bigr]$ (see Appendix~\ref{app:derivations}), and therefore
\begin{equation}
\frac{\partial\mathcal L_n}{\partial\theta_{a,\mu}} = \gamma\,\Tr\Bigl\{\Bigl[\hat G^{(k_n)}_a-\sum_{k=1}^{K}p(k\,|\,\x^{(n)})\,\hat G^{(k)}_a\Bigr]\hat\Lambda_\mu\Bigr\},
\label{eq:entry_gradient}
\end{equation}
where the ground states $|\psi_k\rangle$ and the operators $\hat G^{(k)}_a$ are those of image $n$. Thus, a single Hermitian operator per pixel or class gives all its $d^2$ derivatives.

\subsubsection{Reconstruction from Born probabilities}

Let us consider copies of the ground state $|\psi_k\rangle$ of $\hat H_k$ (prepared for candidate $k$). The energy and its derivatives depend on this state via the projector $\hat\Pi_k=|\psi_k\rangle\langle\psi_k|$, which is determined by the mean values $b_{k\mu}=\langle\psi_k|\hat\Lambda_\mu|\psi_k\rangle$ of the generalised Gell-Mann matrices~\cite{Kimura2003},
\begin{equation}
\hat\Pi_k=|\psi_k\rangle\langle\psi_k|
=\frac{\1}{d}+\frac12\sum_{\mu=1}^{d^2-1}b_{k\mu}\hat\Lambda_\mu .
\label{eq:projector_expansion}
\end{equation}
These mean values need not be measured one by one, since for even $d$ all the entries of the projector are obtained from the outcome probabilities in $2d-1$ orthonormal bases, e.g., in $15$ bases for $d=8$ (Appendix~\ref{app:tomography}).

The class probabilities $p(k\,|\,\x)$ are obtained by inserting the energies $E_k=\Tr(\hat\Pi_k\hat H_k)$ into Eq.~\eqref{eq:class_probability}, while the coefficient derivatives in Eq.~\eqref{eq:entry_gradient} follow if the same projector is substituted into Eq.~\eqref{eq:matrix_gradient}. Hence, $\hat\Pi_k$ is reconstructed once and reused for all the pixel and class coefficients. The average over the minibatch and the Adam update are performed on a classical computer.

If the image resolution is increased at fixed $d$, operator coefficients are added but the measurement bases remain unchanged. On the other hand, every single shot (in whichever of these bases) uses up one copy of the ground state prepared for a given image and candidate label. The number of copies needed for the whole training is counted in Appendix~\ref{app:numerics}.

\subsection{Measurement readout}
\label{sec:measurement}

What is gained if the state of the qudit can adjust to the candidate label? In order to answer this question, we compare the energy readout with a readout in which the $K$ Hamiltonians of an image are evaluated in one common state. The trained operators are kept fixed and the class vector is set to its training mean, $\mathbf 0$, see Fig.~\ref{fig:concept}(c), which gives the Hamiltonian
\begin{equation}
\hat H_{\classfree}(\x)=\hat H_{\mathcal D}(\x,\mathbf 0)=\hat H_{\mathcal X}(\x)+\frac12\sum_{k'=1}^{K}\hat Y_{k'}^2 ,
\label{eq:class_free}
\end{equation}
with the ground state $|\psi_{\classfree}\rangle$ (called the class-free state in the following) and the energy $E_{\classfree}(\x)$.

If class $k$ is selected, the class vector changes from $\mathbf 0$ to $\yc{k}$. By expanding the squares in Eq.~\eqref{eq:hamiltonian} we obtain
\begin{equation}
\hat H_k(\x)=\hat H_{\classfree}(\x)-\sum_{k'=1}^{K} y^{(k)}_{k'}\hat Y_{k'}+\frac12\bigl\lvert\yc{k}\bigr\rvert^2\,\1 .
\label{eq:class_field}
\end{equation}
After substituting Eq.~\eqref{eq:class_vectors} the terms linear in the class operators take the form $-\kappa\hat Y_k+\kappa\sum_{k'} f_{k'}\hat Y_{k'}$, where the second term is common to all candidates. Therefore, only the term $-\kappa\hat Y_k$ changes the eigenstates when the label is switched, while the term proportional to $\1$ shifts all the levels equally.

The energy evaluated in the common state $|\psi_{\classfree}\rangle$, called the single-state energy in the following, depends on the class as
\begin{equation}
\begin{aligned}
\tilde E_k(\x) &= \langle\psi_{\classfree}|\hat H_k(\x)|\psi_{\classfree}\rangle\\
&= A(\x) - \kappa\,\bar y_k(\x) - \kappa^2 f_k ,
\end{aligned}
\label{eq:single_state}
\end{equation}
where $A(\x)$ does not depend on $k$, see Eq.~\eqref{eq:app_mismatch}, and
\begin{equation}
\bar y_k(\x) = \langle\psi_{\classfree}|\hat Y_k|\psi_{\classfree}\rangle , \qquad k=1,\dots,K .
\label{eq:class_expectations}
\end{equation}
are the expectation values of the class operators in the class-free state. In the measurement readout the class of the lowest single-state energy is predicted,
\begin{equation}
k_{\mathrm{meas}}(\x) = \underset{k\in\{1,\dots,K\}}{\arg\min}\,\tilde E_k(\x) = \underset{k\in\{1,\dots,K\}}{\arg\max}\,\bigl[\bar y_k(\x)+\kappa f_k\bigr].
\label{eq:measurement_readout}
\end{equation}
In order to rank all $K$ candidates, the class expectations are estimated on copies of a single state, $|\psi_{\classfree}\rangle$, whereas the energy readout requires a ground state for each of the $K$ labels. If each class occurs equally often in the training, the term $\kappa f_k$ in Eq.~\eqref{eq:measurement_readout} is common to all candidates, and thus the class is determined by the largest expectation value, as in Ref.~\cite{Candelori2026}. In our model the class operators enter the Hamiltonian as well (through their squares in Eq.~\eqref{eq:class_free}), hence they help to determine the state in which they are measured.

The class-free state can be treated as a trial state for every candidate Hamiltonian; according to the variational principle, its energy is an upper bound for the corresponding ground-state energy. The difference is the energy lowering
\begin{equation}
\Delta_k(\x) = \tilde E_k(\x) - E_k(\x) \ge 0 ,
\label{eq:energy_lowering}
\end{equation}
which vanishes if $|\psi_{\classfree}\rangle$ is already a ground state of $\hat H_k$. Let us assume that $k_{\mathrm{meas}}$ is selected by the measurement readout, so that a competing class $k$ lies $\tilde E_k-\tilde E_{k_{\mathrm{meas}}}$ higher in energy. The order is reversed precisely when this initial gap is exceeded by the difference between the energy lowerings of the two classes,
\begin{equation}
\Delta_k-\Delta_{k_{\mathrm{meas}}} > \tilde E_k-\tilde E_{k_{\mathrm{meas}}}.
\label{eq:reversal}
\end{equation}
In particular, the ranking stays unchanged if all energies decrease by the same amount. For a nondegenerate class-free ground state, $\Delta_k$ is given to second order in the field by the expansion in Eq.~\eqref{eq:app_perturbation}.

So far the operators have been kept fixed, but they can also be trained specifically for the measurement readout. To this end, we use the same optimiser and replace $E_k$ by $\tilde E_k$ in the class probabilities, which gives
\begin{subequations}\label{eq:measurement_loss}
\begin{align}
\mathcal L_{\mathrm{meas}}&=-\frac{1}{N_{\rm tr}}\sum_{n=1}^{N_{\rm tr}}\ln p_{\mathrm{meas}}(k_n\,|\,\x^{(n)}),\label{eq:common_loss}\\
p_{\mathrm{meas}}(k\,|\,\x)&=\frac{\exp(-\gamma\tilde E_k(\x))}
 {\sum_{k'=1}^{K}\exp(-\gamma\tilde E_{k'}(\x))} .\label{eq:common_prob}
\end{align}
\end{subequations}
Here, the probabilities depend on the class expectations through Eq.~\eqref{eq:single_state}. Note that a change of a coefficient can change both the observable and the state, so that the gradient of this loss requires the response of the class-free state to the coefficients, which is derived in Appendix~\ref{app:response}.

\section{Results}
\label{sec:results}

\begin{figure}[!t]
\centering
\includegraphics[width=\columnwidth]{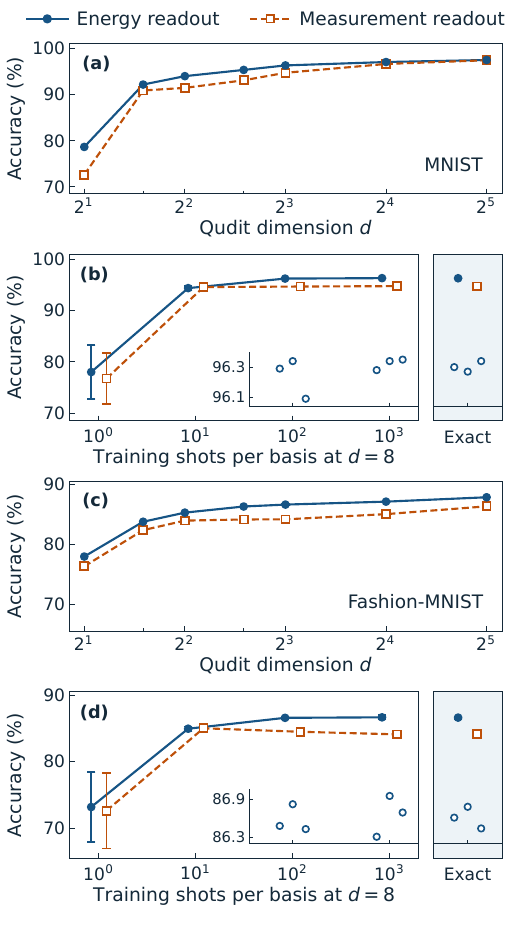}
\caption{Prediction accuracy on the MNIST (a,b) and Fashion-MNIST (c,d) test sets after training on the energy loss, with both readouts applied. Panels (a,c) show the accuracy versus qudit dimension for training with exact Born probabilities, and (b,d) versus shots per basis during training at $d=8$. The horizontal scale is logarithmic, with base two in (a,c), where the minor ticks mark dimensions three and six, and with base ten in (b,d), where the shaded strips show the accuracy after training with exact Born probabilities. At $d=8$ the main panels show means over three initialisations and error bars of one sample standard deviation. Open circles give individual accuracies for the energy readout (insets: $100$ and $1\,000$ shots; shaded strips: exact), ordered by initialisation. Both readouts gain most in mean accuracy between one and ten shots per basis. In (b,d) the two symbols are offset horizontally for visibility. Other dimensions use one initialisation.}
\label{fig:accuracy}
\end{figure}

\begin{figure}[tbp]
\centering
\includegraphics[width=\columnwidth]{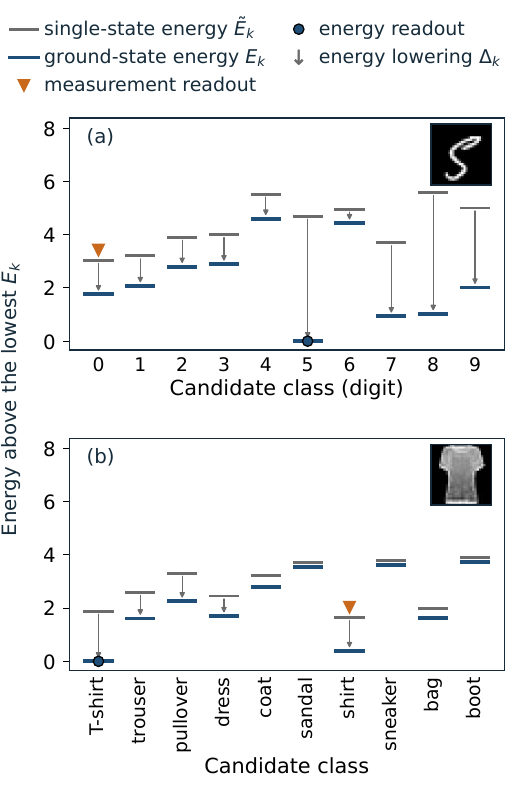}
\caption{Class energies for two test images which are classified correctly by the energy readout only: (a) a handwritten $\figoneclass$ and (b) a \figthreeclass{}. The operators were trained on the class energies at qudit dimension $d=\figoned$, and the energies are counted from the lowest ground-state energy of each image. The single-state energies $\tilde E_k$ in the class-free state $|\psi_{\classfree}\rangle$ are given by grey lines and the ground-state energies $E_k$ by blue lines, while the arrows show the energy lowerings $\Delta_k$. The class selected by the measurement readout is marked by the triangle, i.e., $\figonemax$ in (a) and \figthreemax{} in (b). In both panels the order is reversed due to the larger lowering for the true class, Eq.~\eqref{eq:reversal}, and the resulting minimum is marked by the circle.}
\label{fig:readouts}
\end{figure}

\begin{figure}[!t]
\centering
\includegraphics[width=\columnwidth]{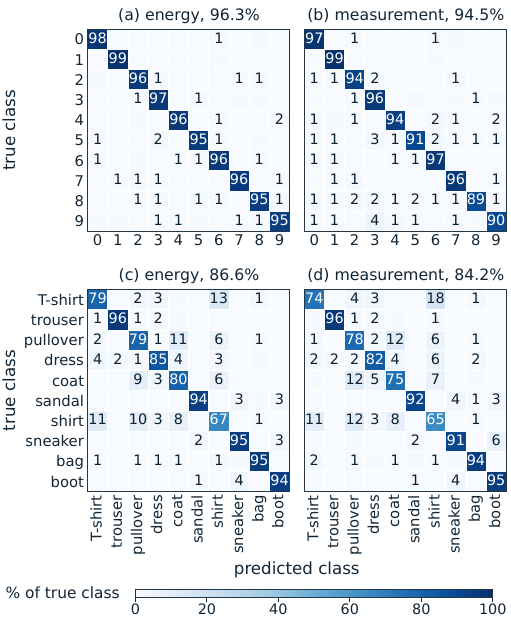}
\caption{Confusion matrices for the first initialisation at qudit dimension $d=\figoned$, with the operators trained on the class energies, Eq.~\eqref{eq:energy_loss}. The panels (a,b) show MNIST and (c,d) Fashion-MNIST. The energy readout is shown in (a,c) and the measurement readout in (b,d). Rows are true classes and columns are predicted classes. The readout and the test accuracy are given in the title of each panel, and the colour scale gives the percentage of each true class assigned to a predicted class. The entries are rounded to integers, and values below half a percent are omitted. The largest confusion of the measurement readout on each data set (nines taken for threes, T-shirts taken for shirts) is reduced by the energy readout.}
\label{fig:classes}
\end{figure}

\begin{figure}[!t]
\centering
\includegraphics[width=\columnwidth]{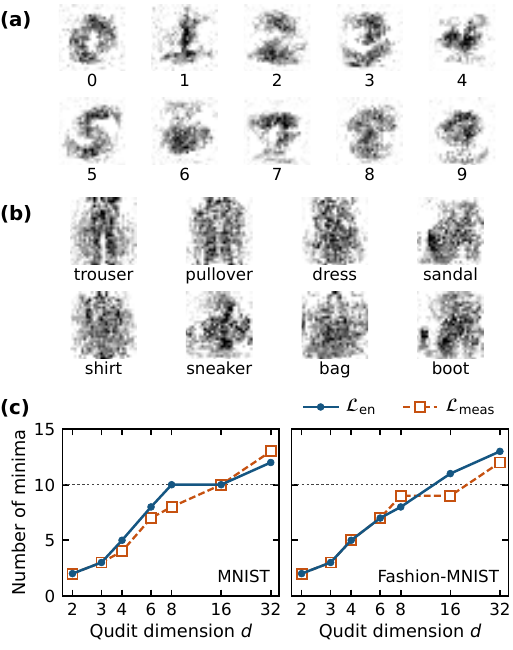}
\caption{Minima reached by joint descent from test images paired with their true classes. The first initialisation is used in all panels. At $d=8$ the operators trained on the class energies give (a) ten prototypes on MNIST and (b) eight on Fashion-MNIST, where the label under each image is the class selected by the final class vector. (c) Number of distinct minima reached from the first $400$ test images ($100$ at $d=32$) for each training objective. Equal counts are denoted by a circle inside a square, and the ten classes are marked by the dotted line. At $d=8$ the MNIST operators trained on the class energies have a distinct minimum for each digit, whereas some classes of clothing share a minimum.}
\label{fig:minima}
\end{figure}

The classification is performed for handwritten digits from MNIST~\cite{LeCun1998} and for images of clothing from Fashion-MNIST~\cite{Xiao2017}; each data set contains grey-scale images of $28\times28$ pixels in ten classes. The first $20\,000$ training images are used, and we report the fraction of all $10\,000$ test images classified correctly. We set $\kappa=2$ and vary $d$ over $2,3,4,6,8,16,32$.

The energy loss of Eq.~\eqref{eq:energy_loss} is minimised by means of ground-state projectors reconstructed from exact Born probabilities at each dimension. At $d=8$ the training is repeated with the probabilities replaced by frequencies obtained from simulated measurements. On the test set the two readouts are always evaluated by exact diagonalisation, hence the sampling noise affects the training only.

\subsection{Accuracy of the two readouts}

If the same trained operators are used in the two readouts, the test accuracy of the energy readout is higher at every dimension shown (with exact Born probabilities during the training), see Fig.~\ref{fig:accuracy}(a,c). On MNIST it reaches $95.33\%$ with six levels for ten digits, whereas on Fashion-MNIST the increase with the dimension is more gradual, and the accuracy is $87.83\%$ at $d=32$.

After the training on the class energies (energy loss), the energy readout at $d=8$ is more accurate than the measurement readout on both data sets, see Fig.~\ref{fig:accuracy}. However, if a second set of operators is trained on $\mathcal L_{\mathrm{meas}}$ for the measurement readout, the differences become much smaller (Table~\ref{tab:own_loss} in Appendix~\ref{app:numerics}).

The largest gain in mean accuracy for both readouts is obtained when the training budget at $d=8$ is increased from one to ten shots per basis, see Fig.~\ref{fig:accuracy}(b,d). With ten shots the mean accuracies of the two readouts are almost the same and the more accurate readout depends on the initialisation. For a hundred shots, on the other hand, the energy readout is more accurate in all three paired runs on each data set, and its mean accuracy is then practically the same as after the training with exact probabilities.

\subsection{Effect of the energy lowering on the predicted class}

The ranking of two labels can change if the energy lowering is larger for one of them than for the other, see Eq.~\eqref{eq:reversal}. Figures~\ref{fig:readouts} and \ref{fig:classes} show this effect for the operators trained on the class energies at $d=8$. In Fig.~\ref{fig:readouts} the measurement readout mistakes a $\figoneclass$ for a $\figonemax$ and a \figthreeclass{} for a \figthreemax{}. In both cases the energy of the true class falls enough to reverse the prediction.

Across the test set, the energy readout mistakes fewer nines for threes and fewer T-shirts for shirts than the measurement readout, see Fig.~\ref{fig:classes}.

The change of state does not only correct predictions: it also spoils some labels which were predicted correctly by the measurement readout. For the operators trained on the class energies the corrected labels clearly outnumber the spoiled ones on both data sets, whereas the balance is reversed for the operators trained on $\mathcal L_{\mathrm{meas}}$. Indeed, the training on the single-state energies favours the true class before the state adjusts, and the subsequent energy lowerings do not enter this loss.

\subsection{Minima of the energy as prototypes of the classes}
\label{sec:minima}

In a Hopfield network patterns are stored in energy minima, and the question arises whether the training of a classifier also produces common minima for images of the same class. In order to answer this question, both the image and the continuous class vector are allowed to vary along the steepest descent of $E(\x,\y)$ in $\z=(\x,\y)$. According to the Hellmann--Feynman theorem, Eq.~\eqref{eq:app_hellmann_feynman}, for a nondegenerate ground state the derivative of the energy with respect to an entry of the joint vector is given by
\begin{equation}
\frac{\partial E}{\partial z_a} = z_a - \bar z_a(\z) ,
\label{eq:joint_gradient}
\end{equation}
where $\bar z_a(\z)$ is the expectation value of $\hat Z_a$ in the ground state of $\hat H_{\mathcal D}(\x,\y)$. With the trained operators kept fixed, these means are collected in $\zbar(\z)$ and the steepest descent is parametrised by a dimensionless variable $t$, whose scale is chosen so that the velocity equals the negative energy gradient,
\begin{equation}
\frac{\mathrm{d}\z}{\mathrm{d}t} = -\bigl[\z-\zbar(\z)\bigr] ,
\label{eq:descent}
\end{equation}
i.e., each coordinate moves towards its instantaneous expectation value. A stationary point satisfies $\z=\zbar(\z)$, and it is a local minimum provided that the Hessian in Eq.~\eqref{eq:app_hessian} is positive definite.

The initial condition at $t=0$ is a test image together with its true class vector. The energy decreases along each trajectory, see Eq.~\eqref{eq:monotone}, and all the initial pairs which were tested end up in a minimum, which is often the same for many images of a given class.

A minimum is assigned to the class whose vector $\yc{k}$ is closest to the final class vector $\y$ of this minimum, which, according to Eq.~\eqref{eq:class_vectors}, amounts to maximising $y_k+\kappa f_k$. At every minimum reached from the test images the same class is given by the energy readout of the final image, which is called a prototype of that class, see Fig.~\ref{fig:minima}(a,b).

The number of minima grows with the dimension of the qudit, see Fig.~\ref{fig:minima}(c). At $d=32$ every class has at least one minimum for both data sets and both training objectives, and some classes have more than one prototype. At smaller dimensions, on the other hand, two classes can share a minimum, e.g., at $d=8$ images of T-shirts and pullovers can reach the same one.

\section{Two coupled qudits}
\label{sec:two_qudits}

So far the whole image together with the candidate label was carried by a single qudit. Let us now consider two qudits of $d$ levels each, i.e., the joint Hilbert space $\mathcal H\otimes\mathcal H$ of dimension $d^2$, where each qudit receives its own part of the input, while the label is shared by both of them. In this section we ask in which situation an interaction between the qudits is needed for the classification.

\subsection{Couplings between the qudits}

Let us denote by $\x^{(1)}$ and $\x^{(2)}$ the parts of the input which are assigned to the first and to the second qudit, respectively, with entries $x^{(q)}_p$, $p=1,\dots,N_q$. Each entry is represented by a pixel operator acting on its own qudit only, i.e., $\hat X^{(1)}_p=\hat M^{(1)}_p\otimes\1$ and $\hat X^{(2)}_p=\1\otimes\hat M^{(2)}_p$, where $\hat M^{(q)}_p$ is a Hermitian $d\times d$ matrix expanded as in Eq.~\eqref{eq:parametrisation}. The form of the Hamiltonian is the same as in Eq.~\eqref{eq:hamiltonian},
\begin{equation}
\begin{split}
\hat H(\x^{(1)},\x^{(2)},\y)={}&\frac12\sum_{q=1}^{2}\sum_{p=1}^{N_q}\bigl(\hat X^{(q)}_p-x^{(q)}_p\1\bigr)^2\\
&+\frac12\sum_{k'=1}^{K}\bigl(\hat Y_{k'}-y_{k'}\1\bigr)^2 ,
\end{split}
\label{eq:two_qudit_h}
\end{equation}
and the readouts, the loss and the training are those of Sec.~\ref{sec:model}. The models which are compared differ only in those terms of the Hamiltonian which act on both qudits.

In the simplest case the class operators are sums of single-qudit operators, i.e., $\hat Y_{k'}=\hat Y^{(1)}_{k'}\otimes\1+\1\otimes\hat Y^{(2)}_{k'}$. The square of the class term in Eq.~\eqref{eq:two_qudit_h} then contains the products $\hat Y^{(1)}_{k'}\otimes\hat Y^{(2)}_{k'}$, which act on both qudits. In the following we compare four models, which differ in the way the two qudits are coupled.

\textit{Uncoupled model.} The products are removed, so that the Hamiltonian becomes a sum of two single-qudit Hamiltonians, one for each part of the input. This model, whose ground state (if nondegenerate) is a product state, serves as the reference.

\textit{Induced coupling.} The products are kept and, up to single-qudit terms, they are an interaction $\sum_{\mu,\nu\ge1}J_{\mu\nu}\hat\Lambda_\mu\otimes\hat\Lambda_\nu$ with $J_{\mu\nu}=\sum_{k'}v^{(1)}_{k',\mu}v^{(2)}_{k',\nu}$, which has no coefficients of its own and whose rank is at most $K$.

\textit{Explicit coupling.} To the uncoupled Hamiltonian we add the interaction
\begin{equation}
\hat H_{\rm int}=\sum_{\mu,\nu=1}^{d^2-1}J_{\mu\nu}\,\hat\Lambda_\mu\otimes\hat\Lambda_\nu ,
\label{eq:explicit_coupling}
\end{equation}
where $J$ is a real matrix of $(d^2-1)^2$ trainable coefficients. It is equal to zero at the beginning of the training, so that this model starts from the uncoupled one.

\textit{Two-body class operators.} The class operators themselves act on both qudits,
\begin{equation}
\hat Y_{k'}=\sum_{\alpha,\beta=0}^{d^2-1}c_{k',\alpha\beta}\,\hat\Lambda_\alpha\otimes\hat\Lambda_\beta ,
\label{eq:two_body_class}
\end{equation}
with $\hat\Lambda_0=\1$, so that the interaction depends on the label which is tested.

The gradient of the loss is obtained as in Sec.~\ref{sec:training} and, since a product of two Gell-Mann matrices of the same qudit is a linear combination of these matrices and the identity, it requires only the mean values of the single-qudit matrices $\hat\Lambda_\mu$ and the correlators $\langle\psi_k|\hat\Lambda_\mu\otimes\hat\Lambda_\nu|\psi_k\rangle$. The same numbers give the class energies, and all of them follow from local measurements, in which each qudit is measured in one of the $2d-1$ bases of Appendix~\ref{app:tomography}.

\subsection{Classification of image pairs}

Let us first consider a label which concerns both inputs at once. The image $A$ is presented to the first qudit and the image $B$ to the second one, with two labels ($K=2$), namely ``same digit'' and ``different digit''. Half of the pairs are of each kind, and the digits as well as their images are drawn uniformly, hence a classifier which always gives the same answer is correct for $50\%$ of the pairs. Without an interaction between the qudits the accuracy cannot exceed $75\%$, whatever their dimension, whereas two interacting qudits can go well beyond this limit.

Two uncoupled qudits cannot solve this task, since the energy of each label is then a sum of one term per qudit, and the difference of the two class energies can be written as
\begin{equation}
E_{\rm same}(A,B)-E_{\rm diff}(A,B)=g(A)+h(B) ,
\label{eq:additive_score}
\end{equation}
where $g$ depends on the first image only and $h$ on the second one only, and the answer is ``same'' if this difference is negative. A sum of this form cannot express that two digits are equal. Indeed, let $A,A'$ be two images of one digit and $B,B'$ two images of another one. If both pairs of the same digit, $(A,A')$ and $(B,B')$, are classified correctly, then $g(A)+h(A')<0$ and $g(B)+h(B')<0$, hence the sum $g(A)+g(B)+h(A')+h(B')$ is negative. On the other hand, if both pairs of different digits, $(A,B')$ and $(B,A')$, are classified correctly, the same sum cannot be negative. Therefore, at least one of the four pairs is always misclassified, and the balanced accuracy of the uncoupled model is at most $75\%$. The same holds for the measurement readout, because the class-free ground state is then a product state.

The training leads even below this bound, because the loss of Eq.~\eqref{eq:energy_loss} is convex in $g+h$ and, since for every image the two kinds of pairs are equally probable, it is minimal for $g+h=0$, i.e., for a classifier which does not distinguish the two labels at all.

After the training the accuracy of the uncoupled model stays close to $50\%$, whereas with the explicit coupling and with the two-body class operators it is above $90\%$ at every dimension considered ($d=4,6,8$), and it is the highest for the two-body class operators. An interaction between the qudits is therefore necessary for this task. The two readouts have almost the same accuracy, and similar results are obtained for pairs of Fashion-MNIST images with the labels ``same class'' and ``different class''. For a label with ten values, namely the sum of the two digits modulo ten, the uncoupled model stays at the level of guessing, whereas the two-body class operators lead to an accuracy far above it.

In the case of the induced coupling the result depends on the initial scale of the class operators. With the protocol used elsewhere in this paper the accuracy stays close to $50\%$, and at $d=4$ the ground states remained close to product states, i.e., the interaction did not develop during the training. However, if the class operators are initialised four times larger, at $d=4$ the induced coupling exceeds the bound as well.

The explicit coupling and the two-body class operators lead to entangled ground states, in contrast to the uncoupled model, where the nondegenerate ground states are product states. The entanglement is weak, however, since at $d=6$ the von Neumann entropy of the reduced state of one qudit, averaged over the test pairs, is far below its largest possible value $\ln d$.

\subsection{Classification of divided images}

The situation is different if one image is divided between the two qudits. Every MNIST image is cut into its left and right half, and one half is assigned to each qudit. The labels are the ten digit classes and the protocol is that of Sec.~\ref{sec:results}. It turns out that at $d=6$ and $d=8$ already two uncoupled qudits are slightly more accurate than a single qudit of the same $d$ which receives the whole image, although the number of trainable parameters is almost the same. The couplings change the accuracy of the energy readout only slightly, whereas the gain is larger for the measurement readout. Hence, for this task the interaction between the qudits plays a minor role, possibly because each half of a digit is almost sufficient to recognise it.

\section{Conclusions}
\label{sec:discussion}

We have proposed an energy-based model for classification with a single qudit. In the proposed scheme the candidate label is included in the Hamiltonian, so that the ground state of the qudit can adjust to each label while the image is kept fixed. The predicted label is the one with the lowest energy.

We have shown that a single qudit with a few levels can recognise handwritten digits and images of clothing, even if there are more classes than levels. Moreover, the minima of the trained energy are images which represent the classes, i.e., the qudit learns their prototypes. For two qudits which receive different images, an interaction between the qudits is necessary in order to recognise whether both images belong to the same class.

Since the gradients of the loss function can be obtained directly from measurements on the qudit, the model can be trained on a quantum device. In this way, the proposed energy-based model opens a new route for quantum machine learning with multi-qudit systems.

\section*{Data availability}

The code used for the simulations, the results underlying the figures and a companion notebook with the detailed derivations are available at \url{https://github.com/MarcinPlodzien/qudit-energy-based-model-quantum-classifier}, which uses the Quimera.jax library~\cite{Quimera}.

\appendix

\section{Reconstruction of the ground state from measurements}
\label{app:tomography}

For a given image and candidate label $k$, the energy as well as its derivatives depend on the ground state via the projector $\hat\Pi_k=|\psi_k\rangle\langle\psi_k|$. In this Appendix we derive the expansion of this projector in the Gell-Mann matrices, and we show that its entries are obtained from $2d-1$ measurement bases.

The identity and the $d^2-1$ traceless matrices $\hat\Lambda_\mu$ form a basis of the Hermitian $d\times d$ matrices, so that one can write $\hat\Pi_k=c_0\1+\sum_{\mu=1}^{d^2-1}c_\mu\hat\Lambda_\mu$. Taking the trace we get $c_0=1/d$, whereas if we multiply by $\hat\Lambda_\nu$ before taking the trace, the normalisation $\Tr(\hat\Lambda_\mu\hat\Lambda_\nu)=2\delta_{\mu\nu}$ gives $c_\nu=b_{k\nu}/2$, where $b_{k\nu}=\Tr(\hat\Pi_k\hat\Lambda_\nu)$ is the mean value of $\hat\Lambda_\nu$. In this way we arrive at Eq.~\eqref{eq:projector_expansion}.

The diagonal entries of the projector are the outcome probabilities of a measurement in the computational basis. In the case of the off-diagonal entries a pair $i<j$, a phase $\alpha\in\{1,\mathrm{i}\}$ and a sign $s=\pm1$ are chosen, and the corresponding measurement vector reads
\begin{equation}
 |u_s^\alpha\rangle=(|i\rangle+s\alpha|j\rangle)/\sqrt2 .
 \label{eq:ket}
\end{equation}
With $\rho_{ij}=\langle i|\hat\Pi_k|j\rangle$ the Born probability of this outcome is given by
\begin{equation}
 p_s^\alpha=\langle u_s^\alpha|\hat\Pi_k|u_s^\alpha\rangle=\tfrac12(\rho_{ii}+\rho_{jj})+s\,\operatorname{Re}(\alpha\rho_{ij}) .
 \label{eq:interfere}
\end{equation}
The difference $p_+^\alpha-p_-^\alpha$ is therefore equal to $2\operatorname{Re}\rho_{ij}$ for $\alpha=1$ and to $-2\operatorname{Im}\rho_{ij}$ for $\alpha=\mathrm i$, so that the entry is given by two differences of probabilities,
\begin{equation}
\rho_{ij}=\tfrac12\bigl(p_+^{1}-p_-^{1}\bigr)-\tfrac{\mathrm i}{2}\bigl(p_+^{\mathrm i}-p_-^{\mathrm i}\bigr) ,
\label{eq:pair_inversion}
\end{equation}
while $\rho_{ji}$ is fixed by Hermiticity. At the same time $p_+^\alpha-p_-^\alpha$ is the mean value of $\alpha^*|i\rangle\langle j|+\alpha|j\rangle\langle i|$, i.e., of the symmetric Gell-Mann matrix of the pair $(i,j)$ for $\alpha=1$ and of the antisymmetric one for $\alpha=\mathrm i$.

The vectors of Eq.~\eqref{eq:ket} which belong to disjoint pairs of levels are orthogonal, hence such pairs can be measured together in a single basis. For even $d$ the levels can be divided into disjoint pairs in $d-1$ ways such that every pair of levels occurs exactly once. For $d=8$, e.g., the levels are labelled by three bits and the level $i$ is paired with $i\oplus m$, where $m$ is one of the seven nonzero three-bit strings and $\oplus$ denotes the bitwise addition modulo two. Each of these divisions provides one basis for $\alpha=1$ and another one for $\alpha=\mathrm i$, which together with the computational basis gives $2d-1$ bases, i.e., $15$ for $d=8$.

Equation~\eqref{eq:projector_expansion} is exact for Born probabilities, whereas in the case of a finite number of shots the probabilities are replaced by the observed frequencies, and the resulting estimate (although Hermitian) can have negative eigenvalues. For this reason, in the sampling study of Appendix~\ref{app:numerics} the pure ground state is estimated by the projector onto the leading eigenvector of this estimate. Since the expectation value of $\hat H_k$ in a normalised vector cannot be smaller than $E_k$, the energy estimated in this way is biased upwards; the bias vanishes as the frequencies converge to the probabilities.


\section{Class energies and their gradients}
\label{app:derivations}

In this Appendix we derive the relations for the class energies which are used in Secs.~\ref{sec:model} and~\ref{sec:results}, i.e., the gradients, the response of the ground state, the derivatives with respect to the image and the class vector, and the energy lowering. Finally, we prove the bound on the number of predicted classes in the case of commuting pixel and class operators.

\subsection{Gradients of the class energies and of the loss}
\label{app:loss}

Let us consider $\hat H(\alpha)$ which depends smoothly on a parameter $\alpha$ and has a nondegenerate ground state $|\psi(\alpha)\rangle$ with the energy $E(\alpha)$. Since the norm of the state is constant, differentiating $E=\langle\psi|\hat H|\psi\rangle$ and using $\hat H|\psi\rangle=E|\psi\rangle$ gives the Hellmann--Feynman theorem~\cite{Feynman1939},
\begin{equation}
\partial_\alpha E = \langle\psi|\partial_\alpha\hat H|\psi\rangle + E\,\partial_\alpha\langle\psi|\psi\rangle = \langle\psi|\partial_\alpha\hat H|\psi\rangle .
\label{eq:app_hellmann_feynman}
\end{equation}
In the Hamiltonian $\hat H_k=\tfrac12\sum_a(\hat Z_a-z^{(k)}_a\1)^2$ the coefficient $\theta_{a,\mu}$ enters only through $\hat Z_a$, and $\partial\hat Z_a/\partial\theta_{a,\mu}=\hat\Lambda_\mu$. Therefore,
\begin{equation}
\frac{\partial E_k}{\partial\theta_{a,\mu}}=\tfrac12\Tr\bigl[\hat\Pi_k\bigl\{\hat Z_a-z^{(k)}_a\1,\hat\Lambda_\mu\bigr\}\bigr]=\Tr\bigl[\hat G^{(k)}_a\hat\Lambda_\mu\bigr] ,
\label{eq:app_entry}
\end{equation}
where the second equality with $\hat G^{(k)}_a$ of Eq.~\eqref{eq:matrix_gradient} follows from the cyclicity of the trace.

For the loss of Eq.~\eqref{eq:image_loss} and any trainable parameter $\theta$ we obtain
\begin{equation}
\frac{\partial\mathcal L_n}{\partial\theta}=\sum_{k=1}^{K}\bigl[\delta_{k,k_n}-p(k\,|\,\x^{(n)})\bigr]\frac{\partial(\gamma E_k)}{\partial\theta} .
\label{eq:chain}
\end{equation}
If an operator coefficient is varied, $\gamma$ stays fixed and Eq.~\eqref{eq:entry_gradient} follows from Eq.~\eqref{eq:app_entry}. On the other hand, if $\ln\gamma$ is varied, the energies stay fixed, which gives Eq.~\eqref{eq:log_scale_gradient}.

\subsection{Response of the ground state}
\label{app:response}

In the training with the measurement readout the class operators are evaluated in the ground state of the class-free Hamiltonian, whose change with the coefficients contributes to the gradient. Let us denote by $|\psi_0\rangle$ a nondegenerate ground state of a differentiable Hamiltonian $\hat H$, with excited eigenstates $|\psi_m\rangle$ and energies $E_m$. Differentiating $\hat H|\psi_0\rangle=E_0|\psi_0\rangle$ and collecting the state derivatives, we obtain
\begin{equation}
 (\hat H-E_0\1)|\partial_\theta\psi_0\rangle
 =-(\partial_\theta\hat H-\partial_\theta E_0\,\1)|\psi_0\rangle.
 \label{eq:response}
\end{equation}
Due to the normalisation, $\langle\psi_0|\partial_\theta\psi_0\rangle$ is purely imaginary, and we choose the phase locally along $\theta$ so that this component vanishes. Projecting Eq.~\eqref{eq:response} onto $\langle\psi_m|$ with $m>0$ we then get
\begin{equation}
 |\partial_\theta\psi_0\rangle=\sum_{m>0}|\psi_m\rangle
 \frac{\langle \psi_m|\partial_\theta\hat H|\psi_0\rangle}{E_0-E_m}.
 \label{eq:state}
\end{equation}
Consequently, the derivative of a class expectation of Eq.~\eqref{eq:class_expectations} reads
\begin{equation}
\partial_\theta\bar y_k=
\langle\psi_{\classfree}|\partial_\theta\hat Y_k|\psi_{\classfree}\rangle
+2\,\mathrm{Re}\,\langle\psi_{\classfree}|\hat Y_k|\partial_\theta\psi_{\classfree}\rangle ,
\label{eq:observable_response}
\end{equation}
where $|\partial_\theta\psi_{\classfree}\rangle$ is given by Eq.~\eqref{eq:state} with the eigenstates and energies of $\hat H_{\classfree}(\x)$.

\subsection{Derivatives of the energy in the joint vector}

In the descent of Sec.~\ref{sec:minima} the operators are kept fixed, while both the image and the continuous class vector in $\z$ are varied. Since $\partial\hat H_{\mathcal D}/\partial z_a=-(\hat Z_a-z_a\1)$, Eq.~\eqref{eq:joint_gradient} follows from Eq.~\eqref{eq:app_hellmann_feynman}, and along the descent of Eq.~\eqref{eq:descent} one has
\begin{equation}
 \frac{\mathrm{d} E}{\mathrm{d} t}=\sum_a\frac{\partial E}{\partial z_a}\frac{\mathrm{d} z_a}{\mathrm{d} t}
 =-\sum_a(z_a-\bar z_a)^2\leq 0.\label{eq:monotone}
\end{equation}
Thus, the energy decreases wherever the gradient is nonzero. In order to test a stationary point we need the second derivatives of the energy. By means of Eq.~\eqref{eq:state} with $\theta=z_b$ we obtain
\begin{equation}
\frac{\partial^2E}{\partial z_a\,\partial z_b} = \delta_{ab}-\chi_{ab}(\z) ,
\label{eq:app_hessian}
\end{equation}
where
\begin{equation}
\chi_{ab}(\z) = 2\,\mathrm{Re}\sum_{m=1}^{d-1}\frac{\langle\psi_0|\hat Z_a|\psi_m\rangle\langle\psi_m|\hat Z_b|\psi_0\rangle}{E_m-E_0} ,
\label{eq:app_chi}
\end{equation}
and $|\psi_m\rangle$ and $E_m$, $m=0,\dots,d-1$, are the eigenstates and eigenvalues of $\hat H_{\mathcal D}(\x,\y)$ in increasing order. The matrix $\chi$ is positive semidefinite and its rank is at most $2(d-1)$, since each excited level contributes the outer products of two real vectors with positive weights. Consequently, the energy can curve downwards in at most $2(d-1)$ directions; a stationary point is a minimum when the largest eigenvalue of $\chi$ is below one.

\subsection{Single-state energy and energy lowering}

For the class vectors of Eq.~\eqref{eq:class_vectors}, the single-state energy of Eq.~\eqref{eq:single_state} takes the form
\begin{equation}
\begin{split}
\tilde E_k ={}& E_{\classfree} + \kappa\sum_{k'=1}^{K} f_{k'}\bar y_{k'} + \tfrac12\kappa^2\Bigl(1+\sum_{k'=1}^{K} f_{k'}^2\Bigr)\\
&- \kappa\,\bar y_k - \kappa^2 f_k ,
\end{split}
\label{eq:app_mismatch}
\end{equation}
whose first line is the constant $A(\x)$ of Eq.~\eqref{eq:single_state}.

In the case of a nondegenerate class-free ground state the leading energy lowering in a weak field can be obtained by means of perturbation theory. Namely, with the field $\hat V_k=-\sum_{k'=1}^{K} y^{(k)}_{k'}\hat Y_{k'}$, Eq.~\eqref{eq:class_field} reads $\hat H_k=\hat H_{\classfree}+\hat V_k+\tfrac12\lvert\yc{k}\rvert^2\1$, and the Rayleigh--Schr\"odinger perturbation theory in $\hat V_k$ gives the ground-state energy
\begin{equation}
\begin{split}
E_k ={}& E_{\classfree} + \langle\psi_{\classfree}|\hat V_k|\psi_{\classfree}\rangle + \tfrac12\bigl\lvert\yc{k}\bigr\rvert^2\\
&- \sum_{m=1}^{d-1}\frac{\lvert\langle\psi_{\classfree,m}|\hat V_k|\psi_{\classfree}\rangle\rvert^2}{E_{\classfree,m}-E_{\classfree}} + O(\hat V_k^3) .
\end{split}
\label{eq:app_perturbation}
\end{equation}
The first line of Eq.~\eqref{eq:app_perturbation} is the single-state energy of Eq.~\eqref{eq:single_state}. Therefore, the sum over the excited states $|\psi_{\classfree,m}\rangle$ of $\hat H_{\classfree}(\x)$ (with energies $E_{\classfree,m}$) is the energy lowering to second order in the field.

\subsection{Bound for commuting pixel and class operators}
\label{app:commuting}

Here we prove the statement of Sec.~\ref{sec:model} on the number of classes predicted by the energy readout. Let us assume that $[\hat X_{ij},\hat Y_{k'}]=0$ for all $i,j$ and $k'$, and that ties between the class energies are resolved by a fixed order of the classes. The Hamiltonian of candidate $k$ is written as $\hat H_k(\x)=\hat A(\x)+\hat B_k$, where $\hat A(\x)=\hat H_{\mathcal X}(\x)$, while $\hat B_k=\hat H_{\mathcal C}(\yc{k})$ does not depend on the image. Due to the assumption we have $[\hat A(\x),\hat B_k]=0$ for every $\x$ and $k$.

Let $\mathcal S$ be the set of classes which are predicted for at least one image, and for every $k\in\mathcal S$ let us choose an image $\tilde\x_k$ for which $k_{\mathrm{en}}(\tilde\x_k)=k$. Since $\hat A(\tilde\x_k)$ and $\hat B_k$ commute, among the ground states of their sum there is a common eigenvector $|\phi_k\rangle$ of both operators, i.e.,
\begin{equation}
\begin{split}
\hat A(\tilde\x_k)|\phi_k\rangle&=a_k|\phi_k\rangle,\qquad \hat B_k|\phi_k\rangle=b_k|\phi_k\rangle,\\
E_k(\tilde\x_k)&=a_k+b_k .
\end{split}
\label{eq:app_commuting_witness}
\end{equation}
We show that $\langle\phi_k|\phi_l\rangle=0$ for any two different classes $k,l\in\mathcal S$. Let us assume the contrary, and let $\hat P_k$ be the projector onto the eigenspace of $\hat A(\tilde\x_k)$ with the eigenvalue $a_k$. Since $\hat P_k|\phi_k\rangle=|\phi_k\rangle$, we get $\langle\phi_k|\hat P_k|\phi_l\rangle=\langle\phi_k|\phi_l\rangle\neq0$, and hence $\hat P_k|\phi_l\rangle\neq0$. Moreover, $\hat P_k$ commutes with $\hat B_l$, because it is a function of $\hat A(\tilde\x_k)$. Therefore, the vector $\hat P_k|\phi_l\rangle$ is an eigenvector of $\hat A(\tilde\x_k)$ with the eigenvalue $a_k$ and, at the same time, of $\hat B_l$ with the eigenvalue $b_l$, so that $E_l(\tilde\x_k)\le a_k+b_l$ due to the variational principle. On the other hand, the class $k$ is predicted for $\tilde\x_k$, which gives
\begin{equation}
a_k+b_k=E_k(\tilde\x_k)\le E_l(\tilde\x_k)\le a_k+b_l ,
\label{eq:app_commuting_chain}
\end{equation}
i.e., $b_k\le b_l$. The same reasoning with $k$ and $l$ interchanged leads to $b_l\le b_k$. Hence $b_k=b_l$, the inequalities in Eq.~\eqref{eq:app_commuting_chain} become equalities, and we obtain $E_k(\tilde\x_k)=E_l(\tilde\x_k)$ as well as $E_k(\tilde\x_l)=E_l(\tilde\x_l)$. In other words, both classes have the lowest energy for both images, and a fixed order of the classes cannot select $k$ for $\tilde\x_k$ and $l$ for $\tilde\x_l$, which contradicts the choice of these two images.

The vectors $|\phi_k\rangle$ with $k\in\mathcal S$ are therefore mutually orthogonal, and there can be at most $d$ of them, i.e., at most $d$ different classes are predicted. Since no image of a class outside $\mathcal S$ is classified correctly, for $K>d$ classes with the same number of test images the accuracy is at most $d/K$ (in the general case it is bounded by the total fraction of the $d$ most frequent classes). Note that the ground states were not assumed to be nondegenerate.

\section{Training and numerical results for a single qudit}
\label{app:numerics}

In this Appendix we describe the training of the operators and we compare the energy and measurement readouts in more detail.

\subsection{Training protocol}

All pixel intensities are divided by $255$ before the mean training image is subtracted. The initial coefficients are independent Gaussian random numbers with zero mean and with the standard deviation $\varsigma/\sqrt{2d}$ for the Gell-Mann matrices and $\varsigma/d$ for the identity, where $\varsigma$ is the standard deviation of the entries of all joint training vectors. Each of the $4\,000$ updates, performed by means of Adam~\cite{Kingma2014} with a cosine learning-rate schedule from $3\times10^{-3}$ to $1.5\times10^{-4}$, uses $250$ distinct images drawn at random.

The ground states are obtained by diagonalisation, while the gradient for the energy classifier of Fig.~\ref{fig:accuracy} is reconstructed from exact Born probabilities. In the training for Figs.~\ref{fig:concept} and \ref{fig:readouts}--\ref{fig:minima}, as well as in the training for the measurement readout, which requires the state response of Eq.~\eqref{eq:state}, automatic differentiation~\cite{Quimera} is used instead. For the first initialisation at $d=8$ the two ways of computing the gradient gave identical test predictions on each data set.

\begin{table}[t]
\caption{Test accuracy (\%) for each readout trained with its own loss. The values at $d=8$ are averaged over three paired initialisations, whereas at each other dimension one initialisation is used.}
\label{tab:own_loss}
\begin{ruledtabular}
\begin{tabular}{c@{\quad}cc@{\qquad}cc}
 & \multicolumn{2}{c}{MNIST} & \multicolumn{2}{c}{Fashion-MNIST}\\
$d$ & Energy & Measurement & Energy & Measurement\\
\hline
$2$ & $78.64$ & $76.80$ & $77.95$ & $78.06$ \\
$3$ & $92.16$ & $91.99$ & $83.75$ & $83.36$ \\
$4$ & $93.98$ & $93.46$ & $85.27$ & $85.07$ \\
$6$ & $95.33$ & $94.92$ & $86.29$ & $85.86$ \\
$8$ & $96.30$ & $96.05$ & $86.61$ & $86.29$ \\
$16$ & $97.04$ & $97.19$ & $87.10$ & $87.19$ \\
$32$ & $97.48$ & $97.20$ & $87.83$ & $87.51$ \\
\end{tabular}
\end{ruledtabular}
\end{table}

\subsubsection{Number of state preparations}

For each of the $B$ images in a minibatch and each of the $K$ candidates, $S$ measurements are made in each of $M$ bases. Since each measurement requires a fresh copy of the ground state, the total number of preparations over $T$ updates is
\begin{equation}
N_{\rm prep}=T B K M S .
\label{eq:copies}
\end{equation}
At $d=8$ and with ten shots per basis, a run of $4\,000$ updates requires about $1.5\times10^9$ preparations.

\subsubsection{Finite sampling during training}

The training at $d=8$ was repeated with $1$, $10$, $100$ and $1\,000$ shots per measurement basis, image and candidate label. In each of three initialisations the same starting coefficients and batches were used at every shot count as well as in the calculation with exact Born probabilities. At each update the state was reconstructed from the observed frequencies, and the projector onto the leading eigenvector of the reconstructed matrix was used in order to estimate both the energy and its derivatives. Ideal state preparation and basis rotations were assumed.

\subsection{Comparison of the energy and measurement readouts}

Table~\ref{tab:own_loss} compares classifiers trained for their respective readouts, with the gradients computed as described above. The energy classifier is more accurate at most of the dimensions, but the differences are small, and at $d=64$ (tested on Fashion-MNIST only, with three paired initialisations and automatic differentiation for both classifiers) the mean accuracies are equal.

\bibliography{refs}

\end{document}